# Bandwidth Overshoot in Quantum Feature Maps Under Distribution Shift

Akshay Bhagwan Sonawane[*], Sophie Choe, and Lakshman Tamil

*Department of Electrical and Computer Engineering, The University of Texas at Dallas, Richardson, TX, USA.*

[*]*Corresponding author: akshaysonawane18596@gmail.com*

## Abstract

Quantum feature-map bandwidth controls the geometry and sensitivity of quantum representations, yet it is typically selected using validation data from the source distribution. Whether this bandwidth remains suitable under distribution shift is less understood. We investigate this question using periodic ($R_Y$) and Gaussian radial basis function (RBF) fidelity kernels across three medical imaging distribution shifts and four same-source controls. All experiments used noiseless simulations, with preprocessing fitted exclusively on source data and hyperparameters selected through source validation. Across all three shifts, both kernel families exhibited bandwidth overshoot. The source-selected bandwidth exceeded the best-performing target bandwidth within the tested grid. The resulting loss in area under the receiver operating characteristic curve (AUC) ranged from 0.004 to 0.010 for the Organ view shifts and from 0.080 to 0.111 for the external oral-lesion cohort. At source-selected bandwidths, Gram matrices exhibited substantially higher effective ranks than at target-optimal bandwidths, consistent with a preference for smoother representations under shift. Trained four-qubit $R_Y$ and instantaneous quantum polynomial-time (IQP) circuits exhibited the same overshoot direction across five random seeds on the oral task. A retrospective $R_Y$-kernel probe closely tracked the trained circuit’s target AUC across bandwidths (Spearman correlation = 0.964), although it required target labels. Logistic regression on the same frozen features outperformed both source-selected quantum kernels across all three shifts. These findings reveal a limitation of source validation for quantum encoding-scale selection. Bandwidths that perform well in distribution can produce overly sharp representations under distribution shift.

## 1 Introduction

Quantum machine learning models that process classical data first need to encode the input features into quantum states (Biamonte et al. 2017; Cerezo et al. 2022). How these features are encoded influences the patterns that a model can learn (Havlíček et al. 2019; Schuld and Killoran 2019; Schuld et al. 2021). Across various encoding methods, features undergo scaling before being transformed into rotation angles, displacement amplitudes, or Hamiltonian coefficients. This scale is referred to as the encoding bandwidth, c. Although it may appear to be a simple preprocessing parameter, it changes the geometry of the quantum representation. At sufficiently small bandwidths, the encoded states remain highly similar, and the kernel matrix approaches a constant matrix. Increasing the bandwidth can make states more distinguishable and, in some regimes, produce an approximately identity-like kernel matrix. Earlier studies have shown that bandwidth tuning can improve quantum-kernel generalization (Shaydulin and Wild 2022), alter the kernel spectrum (Canatar et al. 2023), and affect kernel-value concentration (Thanasilp et al. 2024). Therefore, it is an important consideration in quantum-kernel benchmarking (Egginger et al. 2024; Schnabel and Roth 2025).

The bandwidth is commonly selected using validation data drawn from the same source as the training set. This is reasonable when future data follow a similar distribution; however, this assumption may not hold in medical imaging. Images can differ across hospitals, acquisition devices, protocols, and anatomical viewing planes. Such changes can reduce the performance of models evaluated outside their development setting (Zech et al. 2018; Castro et al. 2020; Koh et al. 2021). Research in classical machine learning has addressed model selection during distribution shifts, utilizing methods such as importance weighting (Shimodaira 2000; Sugiyama et al. 2007) and source-domain validation in cases where target data cannot be accessed (Gulrajani and Lopez-Paz 2021). In quantum machine learning, out-of-distribution generalization has also been investigated, including for learned quantum dynamics (Caro et al. 2023), while classical kernel theory describes how a distribution mismatch interacts with the kernel spectrum (Canatar et al. 2021). However, how a bandwidth selected on source validation behaves under shifted deployment data remains less understood.

Our motivation comes from medical image classification. Smartphone photographs of the oral cavity offer an accessible approach to oral-lesion screening, and machine learning methods have been explored for this task (Welikala et al. 2020). In our earlier work, we developed oral-lesion classifiers using limited smartphone image data and evaluated them on external images (Sonawane et al. 2025). Subsequently, we investigated continuous-variable photonic classifiers, selecting encoding scale using source validation (Sonawane et al. 2026). That work motivated a further question: does a bandwidth chosen on source data remain suitable under distribution shift, and how does any mismatch relate to the geometry of the encoded representation?

To examine this question, we distinguish between performance on unseen data from the source distribution and performance on a shifted target. We use a source-only selection protocol. We pick the encoding bandwidth and SVM regularization from source validation. Then we evaluate the fitted models on an in-distribution held-out test set and on a shifted target. The experiments included three primary medical imaging shift settings and four same-source controls. In OrganA→OrganC and OrganA→OrganS, the source and target share the same eleven organ labels and underlying CT collection but differ in viewing plane (Yang et al. 2023). The third setting evaluates oral lesions across cohorts. We compare periodic RY and Gaussian RBF fidelity kernels and train four-qubit RY and IQP circuits on the oral task to examine whether the bandwidth-selection pattern also appears after variational training.

The main contributions are as follows.

1. **A source-only evaluation protocol with in-distribution control.** We select bandwidth and SVM regularization using source validation alone, then evaluate the same fitted models on held-out source data and shifted targets. This separates failures that happen only during a shift from disagreements that also occur in distribution.

2. **Bandwidth overshoot under distribution shift.** For both RY and RBF kernels, the source-selected bandwidth exceeded the best tested target bandwidth across all three primary shift settings. In-distribution evaluations broadly agreed with source selection, while the same-source controls showed no systematic overshoot. The resulting target regret was small for the Organ view shifts but substantially larger for the external oral cohort.
3. **A geometric interpretation of the selection mismatch.** We link how the effective rank of the Gram matrix changes with bandwidth to the different sensitivities of source and target performance. Beyond the source-selected scale, target AUC declined faster than in-distribution AUC in the Organ experiments, indicating why a source-optimal representation can be too sharp under shift.
4. **Evidence beyond fixed-kernel SVMs.** Both trained RY and IQP circuits showed bandwidth overshoot in the same direction on the oral task. This pattern was consistent across five random seeds for each encoding, indicating that the effect is not limited to the fixed-kernel models we tested.
5. **Practical encoding-scale findings and a representation-level probe.** Conventional full-range angle scaling produced poor external results in several settings. Separately, a retrospective RY-kernel target-AUC probe closely followed the bandwidth response of a trained RY circuit. Because the probe uses target labels, it does not establish a source-only or label-free selection rule.

We want to be clear about what this paper does not claim. On the same frozen features, logistic regression beat every source-selected kernel in the three primary shift settings. We therefore make no claim of quantum advantage. We are studying how to validate the classical-to-quantum interface. This applies whether or not a quantum model is the best choice for a given task. All results are from noiseless simulation.

The remainder of the paper is organised as follows. Section 2 reviews quantum fidelity kernels, the role of bandwidth, and model selection under shift. Section 3 describes the data, the encodings and the protocol. Section 4 presents the results in the order of the claims above. Section 5 discusses why the overshoot happens, what a practitioner can do about it, and the limits of the evidence. Section 6 concludes.

# 2 Background and related work

## 2.1 Quantum fidelity kernels and the encoding bandwidth

A quantum feature map $x \mapsto |\psi(x)\rangle$ defines a kernel through the overlap of two encoded states, $k(x, x') = |\langle\psi(x)|\psi(x')\rangle|^2$. This view connects quantum classifiers with classical kernel methods (Havlíček et al. 2019; Schuld and Killoran 2019), and it has been extended to show that many supervised variational quantum models are, in effect, kernel methods with a kernel fixed by the encoding (Schuld 2021). The analogy has limitations: some variational models can do things a fixed kernel cannot, and the reverse also holds (Jerbi et al. 2023). Even so, the encoding decides which functions are easy to represent. For angle encodings, it fixes the accessible Fourier frequencies (Schuld et al. 2021), and repeated or layered uploading of the data enlarges that set (Pérez-Salinas et al. 2020). The embedding itself can also be trained (Lloyd et al. 2020; Hubregtsen et al. 2022).

Previous work shows why bandwidth matters for quantum kernel learning. The choice of encoding and its inductive bias affect generalization (Kübler et al. 2021), while rescaling input features can substantially improve kernel performance (Shaydulin and Wild 2022). Bandwidth also changes the kernel spectrum and the distribution of its eigenvalues (Canatar et al. 2023), and large-scale embeddings can suffer from the concentration of kernel values (Thanasilp et al. 2024). These results require careful interpretation: useful quantum kernels may admit efficient classical approximation (Slattery et al. 2023), and performance depends on the dataset and the classical baselines considered (Huang et al. 2021; Bowles et al. 2024). Recent benchmarks further show that bandwidth and other hyperparameters can matter as much as the choice of feature map (Egginger et al. 2024; Schnabel and Roth 2025). These studies primarily examine bandwidth selection and evaluation within a single distribution.

## 2.2 Kernel geometry and effective rank

A useful summary of kernel sharpness is the effective rank of its Gram matrix, defined as the exponential of the Shannon entropy of its normalized eigenvalues (Roy and Vetterli 2007). A constant Gram matrix has an effective rank of one, whereas an identity matrix has an effective rank equal to the sample size. Increasing bandwidth can make encoded states more distinguishable and increase effective rank, although this behavior depends on the encoding and data (Shaydulin and Wild 2022; Canatar et al. 2023). We use effective rank to compare the geometric regimes associated with source-selected and retrospectively target-optimal bandwidths, not as a new measure or a causal explanation.

## 2.3 Distribution shift and model selection

Distribution shift occurs when the relationship between inputs and labels changes between development and deployment (Moreno-Torres et al. 2012). Classical work has addressed this challenge using importance-weighted fitting (Shimodaira 2000) and cross-validation (Sugiyama et al. 2007), although these approaches require information about the target distribution. When target data are unavailable for model selection, training-domain validation provides a practical and transparent evaluation rule (Gulrajani and Lopez-Paz 2021). We follow this principle: we made all model choices using only source data, and target-optimal bandwidths are examined only retrospectively. Previous work has also characterized the relation between in-distribution and out-of-distribution accuracy (Miller et al. 2021) and used domain classifiers to describe the degree of dataset shift (Rabanser et al. 2019). Most directly related to our interpretation, classical kernel theory shows that a mismatch between training and test distributions interacts with the kernel spectrum (Canatar et al. 2021). This provides a reason why the bandwidth preferred on the source need not remain optimal on the target.

## 2.4 Evaluation pitfalls in medical imaging

Medical-imaging models are known to pick up site and acquisition signals that do not transfer (Zech et al. 2018; Castro et al. 2020). Systematic reviews have found that many published models are not usable, often because the evaluation data were not independent of the development data (Roberts et al. 2021). Leakage between training and validation, for example, through augmented copies or slices of the same patient, inflates validation scores (Yagis et al. 2021; Kapoor and Narayanan 2023). This matters directly for us because the quantity we study is a hyperparameter chosen on validation data. If the validation data were too close to the training data, the selected bandwidth could be too sharp for that reason alone. Sections 3.2 and 3.6 describe how we tested this possibility on the oral data. Quantum methods have been applied to medical images before, including the MedMNIST collection used here (Landman et al. 2022; Yang et al. 2023), but we are not aware of work on how their encoding hyperparameters behave under shift.

## 2.5 Where this study fits

Prior quantum studies established that encoding bandwidth influences kernel generalization, while classical work showed that source-based model selection can be sensitive to distribution shift. Less is known about whether source-selected quantum encoding bandwidth remains suitable on shifted targets, how large any mismatch is, and whether its direction persists in trained circuits. We address these questions by comparing source-selected and retrospectively target-optimal bandwidths using the same fitted models.

# 3 Methods

## 3.1 Study design: one variable at a time

The central question of this paper concerns a single quantity: the encoding bandwidth $c$. To ensure that any observed differences can be attributed solely to changes in encoding bandwidth, all other components of the experimental pipeline are held fixed and shared across settings. Figure 1 illustrates the two stages of this pipeline.

In the first stage, all images, including those from the source training set, selection set, in-distribution held-out test set, and shifted target set, undergo the same feature extraction pipeline across all settings. This pipeline consists of a frozen, ImageNet-pretrained convolutional network, followed by standardization and 16-component principal component analysis (PCA), both fitted exclusively on source data (Section 3.3). Feature extraction and transformation are performed once, before evaluating any bandwidth, and remain fixed across bandwidths within each setting. Consequently, shifted target images enter the quantum stage in the same manner as they would during deployment, projected into a feature space constructed without access to the target data.

In the second stage, the 16 extracted features are encoded into a quantum state using bandwidth $c$. The resulting encoding defines a fidelity kernel, which is then used to train a kernel support vector machine (SVM) on the source training images (Sections 3.4 and 3.5). For each encoding family and bandwidth in a predefined grid, an SVM is trained for every regularization constant $C$ in a separate grid. The value of $C$ yielding the highest area under the receiver operating characteristic curve (AUC) on the selection set is retained. The source-selected bandwidth $c_{\text{src}}$ is subsequently identified as the bandwidth that achieves the highest selection-set AUC. Target labels are never used to select either $c$ or $C$.

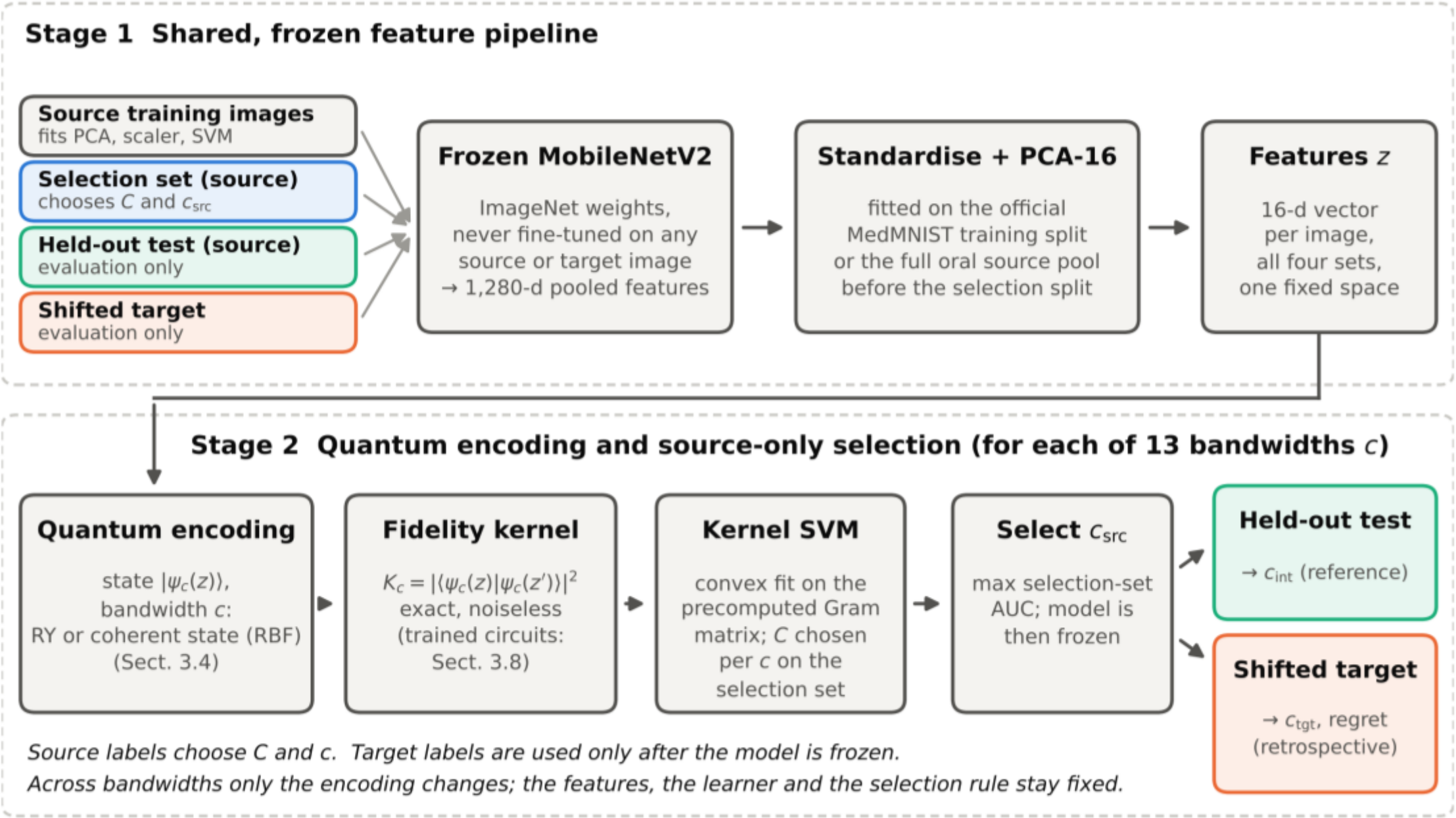

**Fig. 1** Study design. *Stage 1:* all images of every setting (source training, selection, in-distribution held-out and shifted target) pass through one frozen ImageNet MobileNetV2 and one standardisation-plus-PCA step fitted on source data only (Section 3.3). *Stage 2:* for each bandwidth $c$, the 16 features are encoded into a quantum state, the exact fidelity kernel is computed, and a kernel SVM is fitted; $C$ and then $c_{\mathrm{src}}$ are chosen on the source selection set. The frozen model is scored on the in-distribution held-out test, which gives the reference optimum $c_{\mathrm{int}}$, and on the shifted target, which gives the retrospective optimum $c_{\mathrm{tgt}}$ and the regret.

This distinction is important because tuning $C$ separately on the target set at each bandwidth could artificially improve the target performance curve wherever a more favourable $C$ exists. Such tuning would confound the comparison between source-based and target-based bandwidth selection. Under our protocol, the model corresponding to each bandwidth is fully determined using source data before any target evaluation is performed. The target set is then used retrospectively for two purposes: to identify the bandwidth that would have achieved the best target performance and to quantify the performance loss associated with relying on source-based selection. The same fitted models are also evaluated on the in-distribution held-out test set to determine the optimal bandwidth for unseen data drawn from the source distribution.

## 3.2 Datasets and shift settings

Table 1 summarizes the eight experimental settings, comprising three primary distribution-shift settings, one stress test, and four same-source controls.

**Oral lesions (proprietary → Mendeley).** The source dataset consists of 4,449 smartphone-acquired oral lesion images, including augmented samples, derived from a proprietary collection of 841 original images (290 suspicious and 551 non-suspicious) obtained by practicing dentists in India (Sonawane et al. 2025). A stratified 20% split (seed 42) assigns 890 images to the selection set, with the remaining 3,559 images used for training. An additional 100 proprietary images (50 suspicious and 50 non-suspicious), excluded from the source pool, serve as the in-distribution held-out test set. The primary external target is the publicly available Mendeley oral image dataset, described as comprising 323 original images (165 benign and 158 malignant) acquired using mobile and intraoral cameras in Karnataka, India (Chandrashekar et al. 2021). Our evaluation included 324 entries (165 labeled benign and 159 labeled malignant). Two entries labeled malignant had distinct file paths but identical PCA feature vectors. Both were retained, giving 323 distinct PCA feature vectors across the 324 entries. Whether they corresponded to the same image could not be verified. A secondary target consists of 31 images (21 suspicious and 10 non-suspicious) from the public Kaggle oral cancer dataset (Barot and Suthar 2020; Sonawane et al. 2026). Both external cohorts come from distributions different from the proprietary source. A nearest-neighbor diagnostic in the standardized feature space yielded median distances to the nearest source training image of 1.92 for the selection set, 2.33 for the in-distribution held-out test, 2.46 for Mendeley, and 2.79 for Kaggle, indicating greater feature-space separation for the external cohorts. Given the limited size of the Kaggle subset, it is treated as a secondary confirmatory target rather than an independent basis for conclusions.

**Table 1.** Settings and data roles. Counts are images. Source selection uses the selection set only; the in-distribution held-out test and the target are used only for evaluation.

| Setting | Type | Source training pool | Selection set (n) | In-distribution held-out test (n) | Shifted target (n) | No. of classes |
|---|---|---:|---|---|---|---:|
| Oral | shift | proprietary, 4,449 (training part 3,559) | random stratified 20% carve (890) | proprietary held-out (100) | Mendeley (324); Kaggle (31) as second target | 2 |
| OrganA → OrganC | shift | OrganA train, 34,561 | OrganA official val (6,491) | OrganA test (17,778) | OrganC test (8,216) | 11 |
| OrganA → OrganS | shift | OrganA train, 34,561 | OrganA official val (6,491) | OrganA test (17,778) | OrganS test (8,827) | 11 |
| Pneumonia → Chest | shift (stress test) | PneumoniaMNIST train, 4,708 | official val (524) | Pneumonia test (624) | ChestMNIST test (22,433) | 2 |
| Blood | control | 11,959 | official val (1,712) | — | official test (3,421) | 8 |
| Derma | control | 7,007 | official val (1,003) | — | official test (2,005) | 7 |
| OrganA | control | 34,561 | official val (6,491) | — | official test (17,778) | 11 |
| Breast | control | 546 | official val (78) | — | official test (156) | 2 |

**OrganA → OrganC and OrganA → OrganS.** OrganAMNIST, OrganCMNIST, and OrganSMNIST comprise axial, coronal, and sagittal views of abdominal CT volumes from the Liver Tumor Segmentation (LiTS) benchmark, sharing the same eleven organ classes (Xu et al. 2019; Bilic et al. 2023; Yang et al. 2023). Across all three datasets, the official training, validation, and test splits are derived from 115, 16, and 70 CT scans, respectively. We use OrganA for training, its official validation split (6,491 images) for bandwidth selection, and its test split (17,778 images) for in-distribution evaluation. The OrganC (8,216 images) and OrganS (8,827 images) test splits serve as separate shifted targets. Since the source and target datasets share identical organ classes and originate from the same underlying CT collection, these settings allow us to examine the effects of viewing plane changes without introducing a different classification task. Furthermore, the in-distribution test and target splits are derived from the same 70 CT scans, providing a controlled setting for evaluating generalization across different anatomical viewing planes. A five-fold logistic-regression domain classifier separated OrganA training features from OrganS target features with an AUC of 0.912, which confirms that the view change is a substantial covariate shift in this representation (Rabanser et al. 2019).

**Pneumonia → Chest (stress test).** We trained on PneumoniaMNIST (Kermany et al. 2018), used its official validation split (524 images) for bandwidth selection, and evaluated its test split (624 images) for in-distribution performance. The ChestMNIST test split (22,433 images), using the binary pneumonia label (index 6), serves as the external target (Wang et al. 2017). The two datasets differ in patient populations, acquisition institutions, and labeling procedures, making this a challenging cross-dataset transfer setting. We therefore include it as a stress test rather than a primary distribution-shift setting, as the target classification task is difficult to learn from the source data (Section 4.6).

**Same-source controls.** BloodMNIST (Acevedo et al. 2020), DermaMNIST (Tschandl et al. 2018), OrganAMNIST and BreastMNIST (Al-Dhabyani et al. 2020) serve as same-source controls. For each dataset, we use the official training split for model training, the validation split for bandwidth selection, and the test split for evaluation (Yang et al. 2023). Since the evaluation data are drawn from the same source distribution, these controls provide a reference for assessing how often bandwidth-selection discrepancies arise from sampling variability rather than distribution shift.

## 3.3 Shared frozen feature pipeline

All images across the eight experimental settings, including those from shifted target datasets, were processed using the same feature extraction architecture: torchvision MobileNetV2 with ImageNet-pretrained weights (IMAGENET1K_V2) (Sandler et al. 2018). The classification head was removed, and all backbone weights were frozen, with no fine-tuning performed on either source or target medical images. Grayscale MedMNIST images were replicated across three channels, while the original MedMNIST images were loaded at $128 \times 128$ pixels. The proprietary oral images, originally acquired at varying resolutions, were manually cropped to retain relevant intraoral regions, following our previous work (Sonawane et al. 2025; Sonawane et al. 2026). All images were subsequently processed using the standard transformations associated with the pretrained ImageNet weights, including resizing, a $224 \times 224$ centre crop, and ImageNet normalization. The backbone produced a 1,280-dimensional feature vector through global average pooling.

The extracted features were standardized and reduced to 16 dimensions using principal component analysis (PCA). Both transformations were unsupervised and fitted using source data only. For the MedMNIST settings, the official training split was used, whereas for the oral setting, the full proprietary source pool of 4,449 images was used before the 20% selection split. Thus, the 890 oral selection images contributed to both transformations without the use of their labels. The fitted transformations were subsequently applied without modification to the corresponding selection, held-out test, and shifted target sets. The retained 16 principal components explained 29.8% of the feature variance for OrganA and approximately 45.3% for the oral source. For the RY and radial basis function (RBF) kernels and the trained quantum circuits, the PCA features were standardized again using the source training subset, yielding the final feature representation denoted by $z \in \mathbb{R}^{16}$. Features were extracted once per setting and stored in a cache.

The frozen backbone was chosen to isolate the effect of encoding bandwidth by preventing changes in the learned feature representation across encoding families, bandwidths, and random seeds. This design also avoids target-specific adaptation and provides a consistent basis for comparison across all eight settings. Reducing the extracted features to 16 dimensions makes them compatible with the quantum encodings considered in this study, following the hybrid quantum-classical approach commonly used in image classification (Mari et al. 2020).

However, the frozen ImageNet-pretrained representation may not be optimal for the medical imaging tasks considered. Unlike the earlier photonic classification study, which used a MobileNetV1 backbone trained on the oral source data (Sonawane et al. 2026), the present work deliberately avoids source-specific representation learning to prevent it from influencing bandwidth selection. Consequently, absolute AUC values should not be directly compared with those of the earlier study, and the conclusions remain conditional on the frozen feature representation (Section 5.3).

## 3.4 Encodings and their fidelity kernels

**RY (periodic).** Each standardized feature $z_i$ is encoded into a separate qubit using $R_Y(cz_i)|0\rangle$, producing a 16-qubit product state with the fidelity kernel

$$k_{\mathrm{RY}}(z, z'; c) = \prod_{i=1}^{16} \cos^2 \left( \frac{c\,(z_i - z'_i)}{2} \right). \tag{1}$$

This closed-form kernel is periodic in each feature coordinate, with period $2\pi/c$.

**RBF (Gaussian; coherent-state).** Each feature is encoded as the real displacement amplitude $cz_i$ of a coherent state, giving the Gaussian fidelity kernel

$$k_{\mathrm{RBF}}(z, z'; c) = \exp(-c^2 \parallel z - z' \parallel^2), \tag{2}$$

For coherent states, the squared overlap is $\exp(-|\alpha - \beta|^2)$ (Weedbrook et al. 2012). For small feature differences, $\cos^2(u/2) \approx \exp(-u^2/4)$, so the RY kernel at encoding scale $c$ locally approximates the RBF kernel at $c/2$. However, the RBF kernel decays monotonically with feature-space distance, whereas the RY kernel is periodic. The two families are therefore evaluated on their respective encoding-scale grids.

**Full-range default (MinMax arm).** As a conventional baseline, each PCA feature is MinMax-scaled to $[-\pi, \pi]$ using a source-fitted scaler, with out-of-range target values clipped to that interval. The RY kernel in Eq. (1) is then applied to these features with rotation multiplier $\alpha$; $\alpha = 1$ corresponds to the full-range default. This arm tests the conventional angle-scaling choice separately from the standardised-feature bandwidth sweep.

## 3.5 Kernel SVM and Training Settings

A kernel support vector machine (SVM) was adopted to evaluate the effect of encoding bandwidth through the kernel Gram matrix. According to the representer theorem, the learned decision function can be expressed as a weighted sum of kernel evaluations involving the training samples (Schölkopf et al. 2001). Kernel SVMs are widely used in quantum kernel methods (Havlíček et al. 2019; Schuld and Killoran 2019; Shaydulin and Wild 2022; Schuld 2021). Their convex optimization formulation avoids stochastic parameter initialization, learning-rate selection, and early stopping, allowing bandwidth comparisons without the variability introduced by training variational circuits. For each bandwidth, the SVM regularization constant $C$ was selected exclusively using the source selection set.

All kernel matrices were computed analytically, eliminating finite-shot estimation noise that could otherwise affect bandwidth selection, particularly in regimes where kernel values are concentrated (Thanasilp et al. 2024). To examine whether the observed bandwidth-selection behavior extends beyond kernel SVMs, trained quantum circuits are evaluated separately in Section 3.8, while logistic regression provides a classical reference in Section 3.10. Other kernel learners, such as kernel ridge regression, were not considered.

**Experimental Settings.** A class-balanced SVM was implemented using scikit-learn's `SVC` with a precomputed kernel (Cortes and Vapnik 1995; Pedregosa et al. 2011). The encoding bandwidth was evaluated over 13 values, $c \in \{0.025,0.05,0.075,0.1,0.15,0.25,0.35,0.5,0.75,1.0,1.5,2.0,\pi\}$, while the MinMax arm used nine values, $\alpha \in \{0.025,0.05,0.1,0.15,0.25,0.35,0.5,0.75,1.0\}$. The regularisation constant was selected from $C \in \{0.01,0.1,1,10,100,1000\}$, based on the selection-set AUC, with ties resolved in favor of the smaller $C$. For source training sets exceeding 3,000 images, a fixed random subsample of 3,000 images (seed 42) was used consistently across bandwidths and encoding families. Performance was assessed using the area under the receiver operating characteristic curve (ROC-AUC), calculated from SVM decision scores, with macro-averaged one-versus-rest AUC for multiclass tasks.

## 3.6 Selection rules, regret and uncertainty

Let $A_{\text{sel}}(c)$, $A_{\text{int}}(c)$, and $A_{\text{tgt}}(c)$ denote the AUCs of the source-fixed model at bandwidth $c$ on the selection set, in-distribution held-out test, and shifted target, respectively. The corresponding optimal bandwidths are defined as

$$c_{\text{src}} = \underset{c}{\operatorname{argmax}} A_{\text{sel}}(c), \quad c_{\text{int}} = \underset{c}{\operatorname{argmax}} A_{\text{int}}(c), \quad c_{\text{tgt}} = \underset{c}{\operatorname{argmax}} A_{\text{tgt}}(c). \tag{3}$$

The performance loss associated with source-based bandwidth selection is quantified by the target regret,

$$\text{Regret} = A_{\text{tgt}}(c_{\text{tgt}}) - A_{\text{tgt}}(c_{\text{src}}). \tag{4}$$

Exact ties are resolved in favor of smaller bandwidths for $c_{\text{src}}$ and $c_{\text{int}}$, and larger bandwidths for $c_{\text{tgt}}$, making the comparison conservative with respect to overshoot. The target-optimal bandwidth and regret are retrospective measures and do not represent a deployable target-adaptive selection method.

Uncertainty was assessed using 1,000 bootstrap resamples of the selection and target sets (Efron and Tibshirani 1993). Within each resample, the regularization constant $C$ was held at its original source-selected value for each bandwidth, while $c_{\text{src}}$, $c_{\text{tgt}}$, and regret were recomputed using the same selection rules. The 2.5th and 97.5th percentiles provide the regret interval, while the bootstrap proportion $P(\text{over}) = P(c_{\text{src}} > c_{\text{tgt}})$ quantifies the frequency of bandwidth overshoot. This procedure captures evaluation-sample variability but not variation in the fixed training subsample.

For the Organ settings, an overshoot was considered detected when $c_{\text{src}} > c_{\text{tgt}}$, regret was at least 0.005 AUC, and $P(\text{over}) \geq 0.9$. These criteria were applied to the RY and RBF kernels on OrganA→OrganC and OrganA→OrganS. A secondary exploratory hypothesis was that the target with greater domain-classifier AUC would exhibit a larger $\log_2(c_{\text{src}}/c_{\text{tgt}})$.

As an additional robustness check, the oral dataset was examined for potential overlap between augmented training and selection images, which could favor sharper kernels during bandwidth selection. To address this, a near-duplicate-aware split was constructed by grouping similar images in the standardized PCA feature space before dividing them into training (3,559 images) and selection (890 images) sets. The kernel analysis was then repeated using this alternative split to assess whether the observed bandwidth overshoot persisted.

## 3.7 Kernel geometry

For each encoding family and bandwidth, the kernel Gram matrix was computed using 400 samples from the source training subset. Its effective rank was then calculated as (Roy and Vetterli 2007),

$$r_{\mathrm{eff}}(K) = \exp\left(-\sum_i p_i \log p_i\right), \qquad p_i = \frac{\lambda_i}{\sum_j \lambda_j}, \tag{5}$$

where $\lambda_i$ denotes the eigenvalues of the Gram matrix $K$. The effective rank ranges from 1, when all samples have identical kernel representations, to 400, when the Gram matrix is the identity.

To examine how performance deteriorates beyond the source-selected bandwidth, the decrease in AUC from each curve's maximum was calculated as $\Delta A(c) = \max_{c'} A(c') - A(c)$. The ratio of the target AUC decrease to the in-distribution decrease was then evaluated at bandwidths exceeding $c_{\mathrm{src}}$, providing a measure of their relative sensitivity to increasing bandwidth.

## 3.8 Trained circuits

To examine whether the bandwidth-selection behaviour observed with fidelity kernels extends to variational quantum models, four-qubit classifiers were trained on the oral lesion dataset using PennyLane and PyTorch (Bergholm et al. 2018). The 16 standardized features were encoded in four successive blocks of four, following the data re-uploading approach (Pérez-Salinas et al. 2020). Two encoding strategies were considered: RY angle encoding, with rotations $\mathrm{RY}(c\, z_i)$, and IQP encoding (Havlíček et al. 2019), which uses single-qubit $Z$ rotations and two-qubit $ZZ$ interactions proportional to $c^2 z_i z_j$. Each encoding block was followed by two strongly entangling layers with independent parameters, giving 96 trainable circuit parameters. The expectation value of the Pauli-(X) observable on the first qubit was passed through an affine sigmoid readout, $\sigma(a\langle X_0\rangle + b)$, resulting in 98 trainable parameters. Circuit parameters were initialized uniformly in $[0,2\pi)$, and expectation values were computed analytically without angle clipping.

Training used Adam (Kingma and Ba 2015) with positive-class-weighted binary cross-entropy, a batch size of 64, and a maximum of 300 epochs. Early stopping was applied with patience 50 based on validation AUC, and the learning rate was selected from $\{0.01,0.05,0.1\}$ for each seed and bandwidth. The models were trained on a fixed subsample of 1,500 source images, using the same selection split as the kernel experiments. Five random seeds were evaluated at seven bandwidths, $c \in \{0.05,0.1,0.25,0.5,1,2,\pi\}$, giving 35 runs per encoding. For each seed, the source-selected bandwidth was determined by the highest validation AUC. Possible incomplete convergence was identified when training loss continued to decrease by more than $10^{-4}$ over the final five epochs. These cases were retained in the analysis but interpreted cautiously, particularly the IQP model at $c = 1$.

## 3.9 Representation-Level probe

To examine whether kernel-based evaluation can predict the bandwidth preference of trained circuits, the target AUC of the RY-kernel SVM was used as a representation-level probe at the seven bandwidths shared with the trained RY circuits. Two variants were considered: one with SVM regularization selected for source validation and another selected retrospectively for the target. The resulting AUC curves were compared with the mean target AUC of the trained circuits across five seeds using Pearson and Spearman correlations, mean absolute error, and bandwidth-selection regret. Since the probe requires target labels, it serves only as a retrospective analysis rather than a deployable source-only selection method.

## 3.10 Classical reference

As a classical reference, class-balanced logistic regression was trained on the same 16 standardized features using the full source training set. Its inverse regularization strength was selected from the same regularization grid using the source selection set.

# 4 Results

## 4.1 Source-selected bandwidths are too large under shift

Across the three primary distribution-shift settings, the source-selected bandwidth exceeded the retrospectively optimal target bandwidth for both the periodic RY and Gaussian RBF kernels (Fig. 2; Table 2). This comparison uses models fitted and selected entirely on source data; the target optimum serves only to quantify what is lost after deployment.

The largest discrepancy occurred in the oral cohort. For RY, source selection chose a bandwidth of 1.0, whereas Mendeley performance peaked at 0.025. Target AUC increased from 0.651 to 0.762 at the retrospective optimum, a regret of 0.111 (95% bootstrap interval 0.063–0.163). RBF showed the same direction, with a regret of 0.080 (0.040–0.145). Both kernels also preferred 0.025 on the smaller, 31-image Kaggle target; this secondary cohort is included as corroborating evidence, not as an independent primary test.

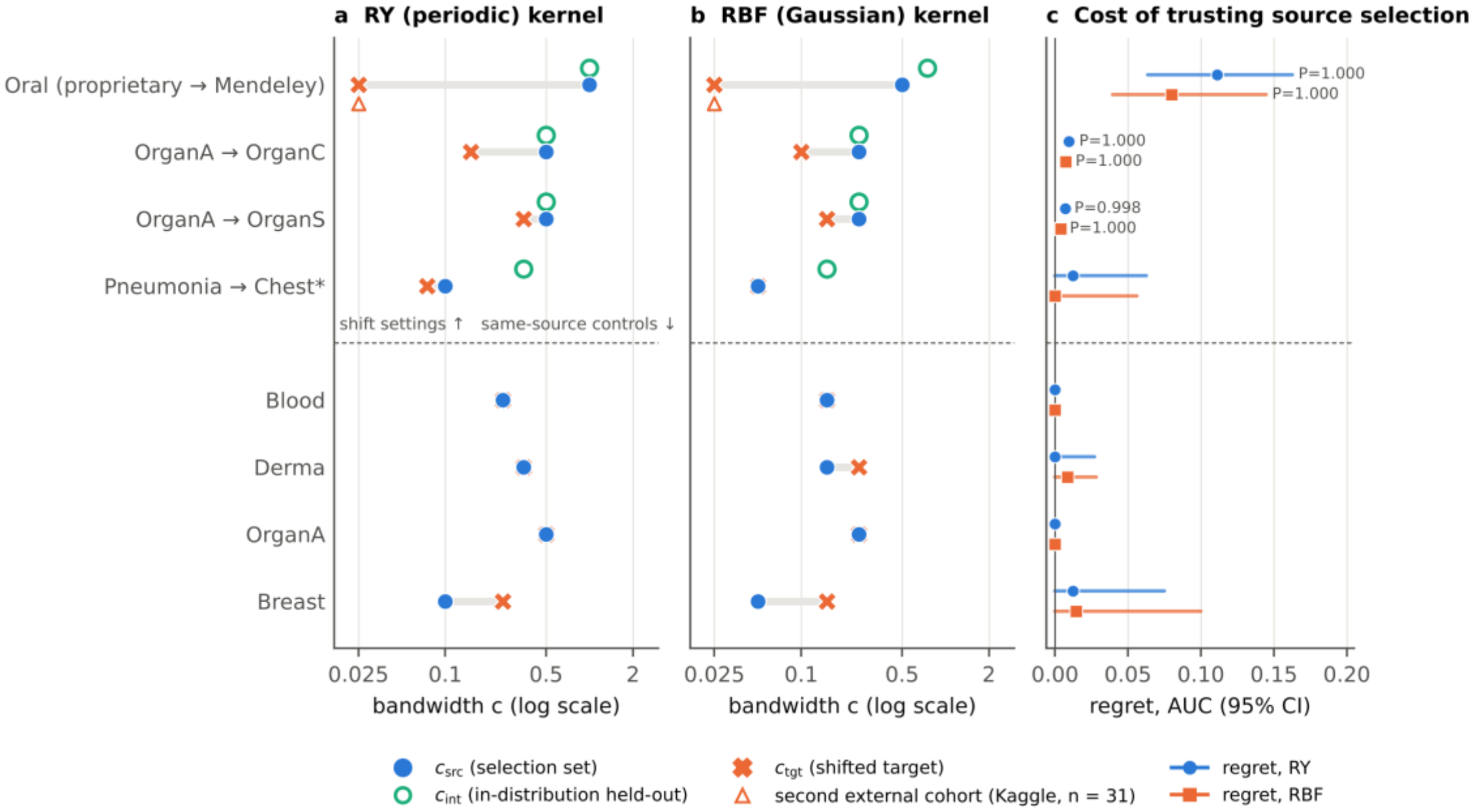

**Fig. 2** Bandwidth selection and regret. (a–b) Source-selected (filled circles), in-distribution-optimal (open circles), and shifted-target-optimal (crosses) bandwidths for RY and RBF. Triangles denote the Kaggle target; controls lie below the dashed divider. (c) Target AUC regret, 95% bootstrap intervals, and overshoot probabilities. *Near-chance stress test.

**Table 2.** Source-selected and retrospectively target-optimal bandwidths in the three primary shift settings. Regret is the target AUC lost by source-only selection; 95% intervals and overshoot probabilities were computed from 1,000 paired bootstrap resamples. RY and RBF use their respective bandwidth grids.

| Setting | Kernel | Source scale | Target scale* | Target AUC: source → best* | Regret (95% interval) | P(overshoot) |
|---|---|---|---|---|---|---|
| Oral → Mendeley | RY | 1 | 0.025 | 0.651 → 0.762 | 0.1113 (0.0635–0.1628) | 1.000 |
| Oral → Mendeley | RBF | 0.5 | 0.025 | 0.670 → 0.749 | 0.0798 (0.0396–0.1448) | 1.000 |
| OrganA → OrganC | RY | 0.5 | 0.15 | 0.868 → 0.878 | 0.0096 (0.0067–0.0126) | 1.000 |
| OrganA → OrganC | RBF | 0.25 | 0.1 | 0.872 → 0.879 | 0.0075 (0.0048–0.0101) | 1.000 |
| OrganA → OrganS | RY | 0.5 | 0.35 | 0.826 → 0.833 | 0.0071 (0.0047–0.0093) | 0.998 |
| OrganA → OrganS | RBF | 0.25 | 0.15 | 0.830 → 0.834 | 0.0040 (0.0020–0.0061) | 1.000 |

**The target scale and best target AUC are retrospective references and were not used during model selection.*

The two Organ view shifts showed smaller but consistent losses. Regret ranged from 0.0040 to 0.0096 AUC, and the bootstrap probability that the source bandwidth exceeded the target optimum was at least 0.998 in all four comparisons (Table 2). Every corresponding regret interval excluded zero. These values are modest in absolute terms, so the evidence supports a consistent direction of overshoot rather than a large performance loss on these datasets.

## 4.2 Controls and validation robustness

The in-distribution held-out sets help distinguish a general failure of source selection from a failure specific to distribution shift. On both Organ targets and for both kernels, the held-out OrganA optimum matched the bandwidth chosen on source validation, with no in-distribution AUC regret. On the oral task, the independent proprietary held-out set also agreed with source selection for RY; for RBF it preferred one grid step higher and lost only 0.013 AUC at the selected bandwidth, compared with 0.080 on Mendeley. These comparisons use the same source-fitted models as the target evaluations.

The four same-source controls showed no systematic overshoot. Blood and OrganA had zero regret with both kernels, as did Derma with RY. Nonzero regrets on Breast and Derma with RBF favored larger, not smaller, test-optimal bandwidths, and none of the controls had a bootstrap overshoot probability above 0.30. Thus, the recurring direction seen under shift was not reproduced in the same-source comparisons.

We also repeated the oral kernel analysis using a near-duplicate-aware training–selection split to address the augmented source pool. The source-selected scales remained 1.0 (RY) and 0.5 (RBF), while Mendeley still favored 0.025. Regret remained 0.100 and 0.073 AUC, respectively, with an overshoot probability of 1.000 for both. The proprietary held-out optimum changed in this rerun, consistent with the uncertainty of a 100-image test, but its regret at source selection (0.012–0.019) remained much smaller than the external regret.

Under the magnitude criterion specified in Section 3.6, three of the four Organ comparisons met all the stated overshoot criteria. The fourth (RBF on OrganA → OrganS) met the direction and bootstrap criteria but had regret 0.0040, below the required 0.005. We retain this distinction rather than treating all four comparisons as threshold successes.

## 4.3 Kernel geometry and sensitivity to sharpness

The AUC curves help explain why source selection favors a bandwidth that is too sharp for the target (Fig. 3). Around the source optimum, in-distribution performance changes little, whereas the shifted-target curve has already begun to decline. At the bandwidths above the source optimum examined for Organ, the loss from each curve’s own peak was 3.2–4.4 times larger on the target than on the in-distribution test. For example, at bandwidth 1.0 in OrganA → OrganC with RY, the respective AUC drops were 0.044 and 0.012.

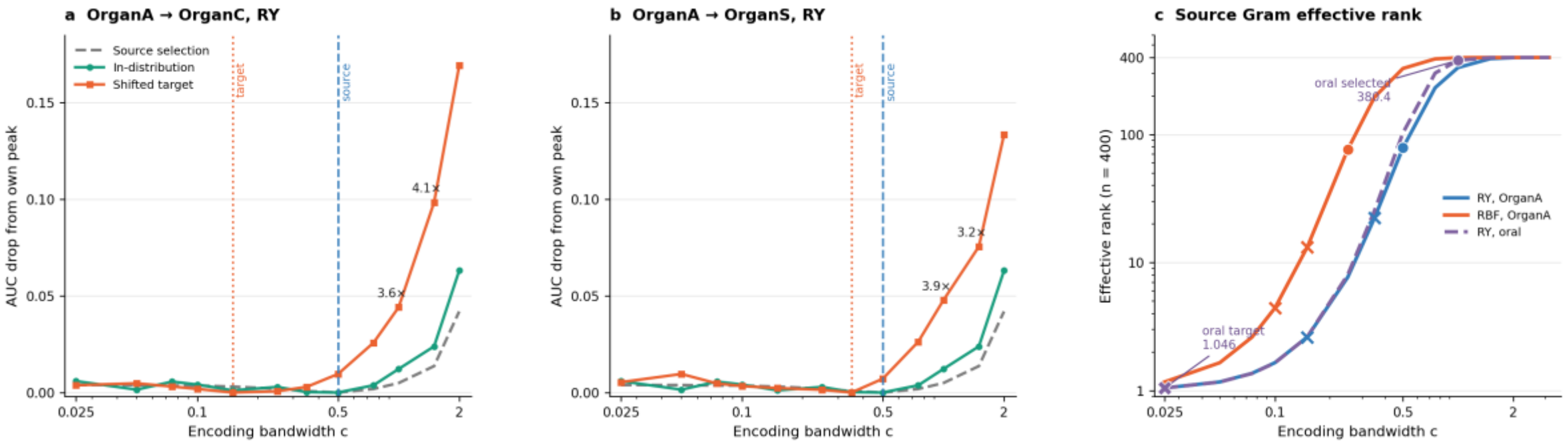

**Fig. 3** Bandwidth sensitivity and kernel geometry. (a–b) AUC drops from each curve’s own maximum for RY on OrganA → OrganC and OrganA → OrganS. Dashed gray, source validation; green, in-distribution OrganA test; orange, shifted target. Vertical lines indicate source-selected (blue) and retrospective target-optimal (orange) bandwidths; annotations give target-to-in-distribution drop ratios. (c) Effective rank of the 400-point source Gram matrix for OrganA RY/RBF and oral RY kernels. Filled circles indicate source-selected bandwidths and crosses indicate retrospective target optima. The oral markers correspond to ranks 380.4 (source selected) and 1.046 (Mendeley optimal).

Effective rank places these differences on a common geometric scale (Fig. 3c). For OrganA, the source-selected RY and RBF kernels had effective ranks of 78.8 and 76.5 (out of 400); the target-optimal kernels had ranks between 2.6 and 22.3 across the two views. The gap was larger in the oral task: the selected RY kernel ($c = 1.0$) had effective rank 380.4 and mean off-diagonal similarity 0.003, whereas the best tested Mendeley bandwidth ($c = 0.025$) had rank 1.046 and mean similarity 0.995. These observations are consistent with a preference for smoother representations under shift, but effective rank alone does not establish a causal mechanism.

## 4.4 Conventional full-range angle scaling

We also evaluated the usual practice of MinMax-scaling features to the full rotation-angle range, without tuning the range for the deployment setting. Relative to the best tested scale, this default lost 0.104 AUC on Mendeley, 0.0125 on OrganA → OrganC, and 0.0174 on OrganA → OrganS. It ranked worst among nine scales on both Organ shifts and on the Pneumonia → Chest stress test, although the latter target was close to chance. In contrast, the default had little regret in most same-source controls. These results argue against treating full-range scaling as a universally safe choice, not against its use when supported by validation.

## 4.5 Trained circuits show the same direction of overshoot

We next tested whether the effect persists after variational training, using four-qubit RY and IQP circuits on the oral task (Fig. 4). Across five seeds, the mean validation and proprietary held-out AUCs were highest at bandwidth 0.25 for both encodings. The mean Mendeley AUC instead peaked at 0.05, reaching 0.749 for RY and 0.745 for IQP; the small Kaggle target also favored 0.05. The source-selected bandwidth exceeded the per-seed Mendeley optimum in all five seeds for each circuit family, with mean target regret 0.028 (RY) and 0.026 (IQP).

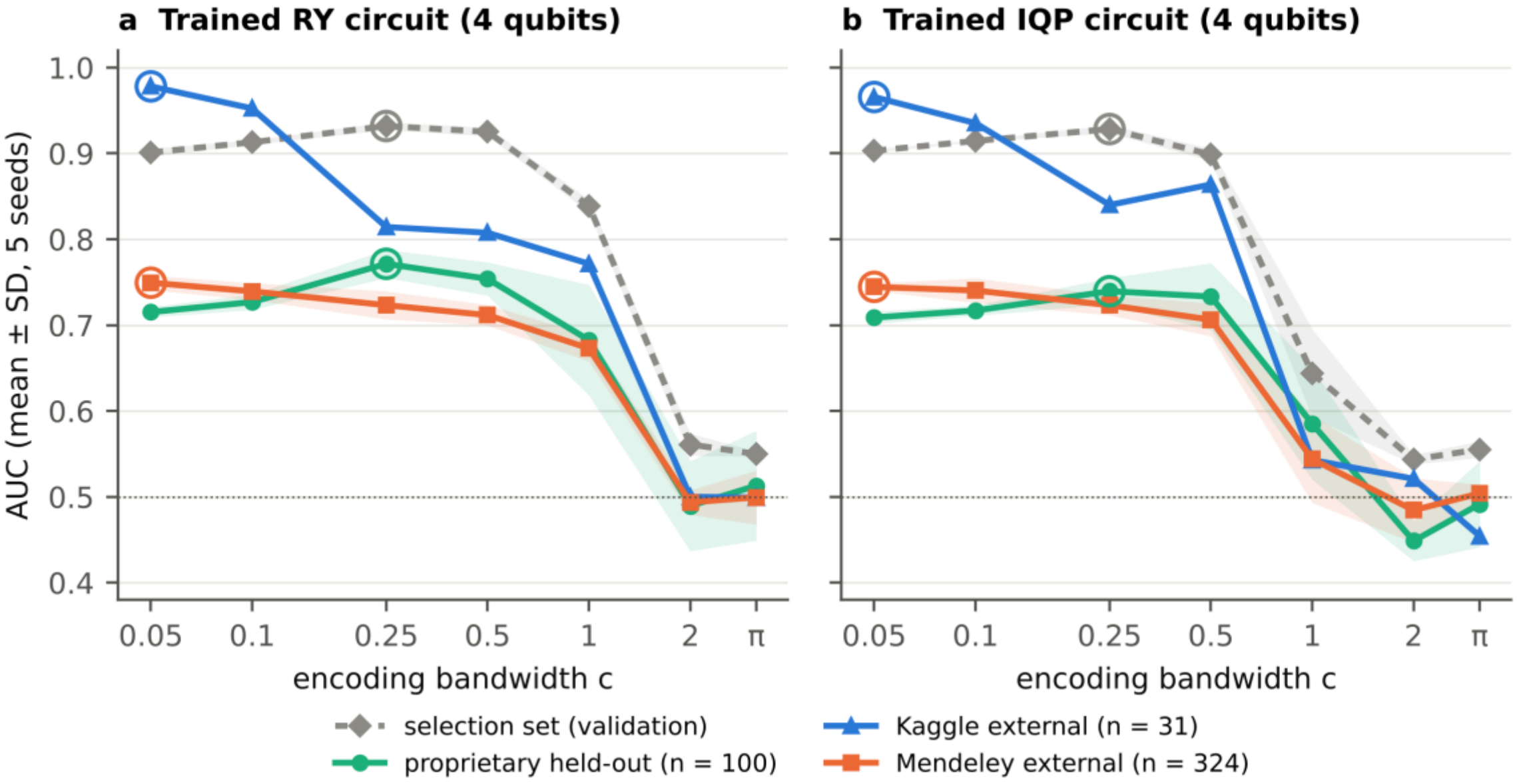

**Fig. 4** Trained four-qubit circuits on the oral task, mean ± SD over five seeds. **(a)** RY encoding. **(b)** IQP encoding. Each curve is a different evaluation set scored with the same trained models; rings mark each curve’s maximum. Shaded bands are ±1 SD (omitted for the 31-image Kaggle set, whose SD exceeds 0.07 at most bandwidths). IQP at $c = 1$ is under-trained (Section 3.8).

The direction therefore carries over from fixed fidelity kernels to trainable, entangling circuits. The measured regret is smaller after training, and several runs were flagged for incomplete convergence (Section 3.8), so the trained results are best read as confirmation of the selection pattern rather than a calibrated estimate of its size for fully optimized circuits.

## 4.6 Secondary analyses and scope

To examine whether kernel-level performance contains information about bandwidth behavior after variational training, we compared the RY-kernel target AUC with the mean target AUC of the trained

RY circuit at the seven shared bandwidths (Fig. 5). The SVM regularization constant was selected on source validation for each bandwidth. The two curves were strongly correlated (Spearman 0.964; Pearson 0.860; mean absolute difference 0.036) and both reached their highest Mendeley AUC at $c = 0.05$. This agreement suggests that the encoding-level geometry can reveal bandwidth trends before circuit training, although the result is exploratory and limited to this encoding and cohort.

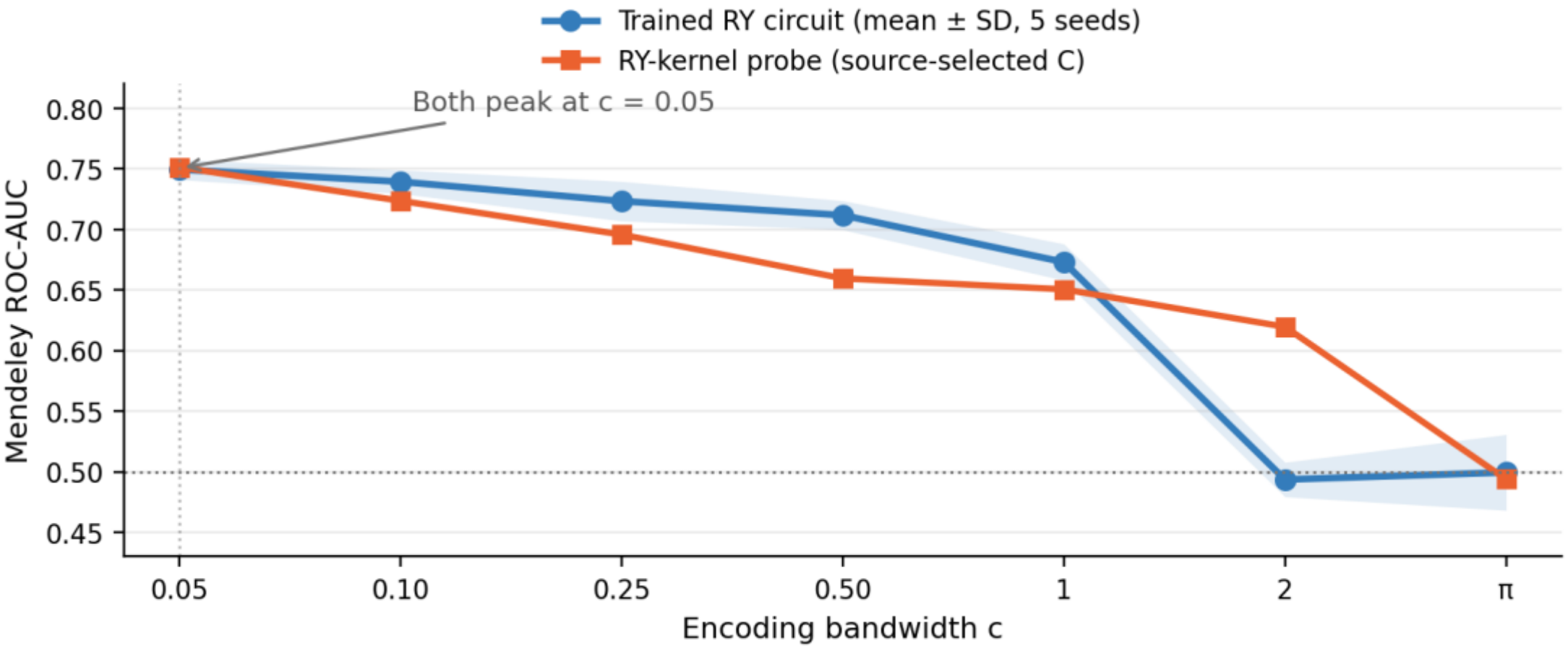

**Fig. 5** Representation-level probe of trained RY behavior on the Mendeley cohort. The blue curve is the five-seed mean ROC-AUC of trained, unclipped RY circuits (shading: ±1 SD). The orange curve is the RY fidelity-kernel SVM ROC-AUC, with regularization C selected using source validation at each bandwidth. Both curves peak at $c = 0.05$; Spearman correlation across seven scales is 0.964. The plotted target-labelled performance comparison is retrospective, not a deployment-time selection rule.

The probe uses target AUC and therefore requires labelled target images; it is not a source-only or label-free selection method. The Pneumonia → Chest stress test was also inconclusive, with target AUC close to chance (approximately 0.58–0.59). Neither result justifies a universal bandwidth-selection rule.

Finally, class-balanced logistic regression on the same 16 features achieved target AUCs of 0.756 (oral), 0.891 (OrganA → OrganC), and 0.833 (OrganA → OrganS), exceeding every kernel at its source-selected bandwidth in those primary settings. We therefore make no claim of quantum advantage. The result concerns the reliability of source-only bandwidth selection, conditional on the shared frozen representation.

# 5 Discussion

## 5.1 Interpretation of the bandwidth overshoot

A bandwidth selected on source validation need not be a poor choice for the source distribution. In our Organ experiments, the selected bandwidth also performed well on unseen OrganA images. However, the coronal and sagittal target datasets preferred smaller bandwidths. This difference can be understood by considering how the encoding bandwidth changes the quantum representation. At smaller bandwidths, the encoded states generally remain more similar, producing a smoother kernel representation. As the bandwidth increases, the states become more distinguishable and the kernel becomes sharper. Although this increased separation can help distinguish samples within the source distribution, it may also make the model more sensitive to changes in the target features. Consistent with this interpretation, target AUC declined faster than in-distribution AUC as bandwidth increased beyond the source-selected value. Consequently, source validation could favor a larger bandwidth without revealing the corresponding performance loss under distribution shift.

The effective-rank analysis further supports this interpretation. The source-selected bandwidths produced Gram matrices with substantially higher effective ranks than those at the best tested target bandwidths, indicating different geometric regimes. However, the effective rank describes the change in representation geometry rather than establishing the cause of performance loss. This interpretation is consistent with classical analyses showing that the evaluation distribution influences kernel behavior (Canatar et al. 2021).

The agreement between the periodic RY and Gaussian RBF kernels suggests that periodic angle aliasing is not required for the observed overshoot, although periodicity may still influence performance in other regimes. The trained RY and IQP circuits on the oral task showed the same selection direction, extending the observation beyond fixed-kernel SVMs. Furthermore, the external regret persisted after repeating the oral kernel analysis with a near-duplicate-aware validation split, suggesting that the similarities between the training and selection images do not fully explain the effect. Nevertheless, the magnitude of the performance loss differed across settings. The Organ regrets remained below one AUC point, whereas the oral cohort experienced a substantially larger loss. While our experiments establish this difference, they do not isolate which properties of the datasets or distribution shifts are responsible.

## 5.2 Implications for validation and model design

These findings do not suggest that source validation should be abandoned. Rather, they show that its effectiveness depends on how well the selection data represent the intended evaluation distribution. When changes in acquisition conditions or patient populations are expected, encoding bandwidth should be treated as an important representation-design parameter rather than a fixed preprocessing choice.

The Organ experiments showed that several bandwidths achieved similar in-distribution performance, although their performance differed on the shifted targets. This suggests that selecting the bandwidth with the highest source validation AUC may not always be the most suitable choice when a distribution shift is expected. Examining the performance across a range of bandwidths can help identify alternative scales that achieve comparable source performance. However, without information about the target distribution, we cannot determine which alternative will generalize best. The results from the conventional full-range MinMax angle scaling further emphasize the importance of evaluating the encoding scale rather than relying on a fixed preprocessing choice.

The second finding concerns what can be learned before training a variational circuit. On the oral task, the target-AUC curve of the RY fidelity-kernel SVM closely followed the trained RY circuit across the seven shared bandwidths, with both reaching their best measured target performance at the same scale. This agreement suggests that the encoding itself contains information about the bandwidth-dependent behavior subsequently observed in the trained model. Such a representation-level probe may help researchers examine candidate encoding scales before performing computationally expensive circuit training. However, the current probe relies on the target AUC, which requires labeled target images. Therefore, we interpret this result as evidence of a relationship between kernel-level representation and trained-model behavior rather than a label-free bandwidth-selection method. Further evaluation across datasets and circuit architectures is needed to determine the extent of this relationship.

## 5.3 Limitations and Scope

The findings depend on frozen ImageNet MobileNetV2 features reduced to 16 PCA components, exact noiseless kernel evaluations, and tested bandwidth grids. A task-adapted representation, broader regularization grid, or noisy hardware could change the preferred scales and their relative performance. The kernel experiments used one fixed training subsample; therefore, the bootstrap confidence intervals describe the evaluation set uncertainty rather than the training set or hardware variability. Trained-circuit evidence comes only from the oral task, with some convergence uncertainty; the Organ trained-circuit behavior remains untested. Whether fitting standardization and PCA on the 3,559 oral training images alone would change the selected bandwidth or target regret remains unknown. The small oral held-out and Kaggle sets also limit confidence in their precise optimum locations, and the Pneumonia-to-Chest stress target was close to chance.

The analysis covers three primary shift settings and four same-source controls, not a representative sample of every deployment shift. It does not show that smaller bandwidths will always be better under shift. The classical logistic regression also outperformed every source-selected kernel on the primary targets; thus, the study makes no claim of quantum advantage. Its contribution is narrower: it identifies a source-validation failure mode of quantum encoding-scale selection and traces the same direction in the tested trained circuits.

# 6 Conclusion

We examined whether the encoding bandwidth selected on source validation remains suitable when medical-image data shift. For the tested RY and RBF kernels, the source-selected bandwidth exceeded the best tested target bandwidth in all three primary shift settings, although the same selection closely agreed with the in-distribution evaluation. The kernel geometry helped characterize this discrepancy: sharper encodings were associated with a faster decline in target performance. Trained RY and IQP circuits showed a similar bandwidth-selection pattern on the oral task, and a target-labeled kernel probe closely tracked the response of the trained RY. These findings suggest that the encoding scale is not merely a preprocessing convention; it is a representation choice whose value depends on the distribution in which a model is evaluated. Our evidence is limited to the tested representations, datasets, and noiseless simulations. It establishes neither a universal smaller-is-better rule nor a target-free selector or quantum advantage.